\documentclass[sigconf,nonacm,balance=false]{acmart}
\usepackage{tabularx}
\usepackage{xurl}

\title[Cross-provider Refusal of AI Agents: Lessons from Revocation in the Web PKI]{Cross-provider Refusal of AI Agents: \texorpdfstring{\\}{}Lessons from Revocation in the Web PKI}
\author{Arjhun Swaminathan}
\authornote{Equal Contribution.}
\affiliation{\institution{SPAR}\city{}\country{}}
\authornote{Part of this work was done while at the University of T\"ubingen.}
\author{Christian Glass}
\authornotemark[1]
\affiliation{\institution{SPAR}\city{}\country{}}
\author{Kevin Kohler}
\affiliation{\institution{SPAR}\city{}\country{}}

\begin{document}

\begin{abstract}

Agent identity standards are currently being written, adopting lessons from the certificate system of the web's public key infrastructure (PKI). When a certificate on the web must be revoked, the safeguards in the web's PKI are set up so that browser vendors can withdraw trust in the certificate for their own users without the web's standards requiring them to push this out or the users asking for it. The drafts of AI agent identity standards copy the web's mechanisms and terminology but do not ensure that revocations travel between different providers, especially for an agent whose principal has lost control of it. Even if credentials issued by a third party are mandatory, an issued identity does not by itself allow a revocation to travel from one provider to the next. We posit that a refusal must carry not only an agent identifier but also the principal, the money or the company behind the agent's authorisation.
\end{abstract}

\maketitle

\section{Introduction}\label{sec:intro}

Current proposals for governing AI agents work under the assumption that someone is willing and able to stop the agents~\citep{Shavitetal2023}. Agent identifiers support this by telling others whom to contact if an agent needs to be stopped~\citep{Chanetal2024}. This assumption fails in the case of \emph{intentional loss of control}, in which a principal (that is, the person, group or legal entity on whose behalf an agent acts) deliberately builds an agent to keep running without the principal's continued consent. Such an agent might still use services operated by others, such as hosting, payments and model access, and any of these providers may be able to refuse it. However, a refusal stays with the provider that made it. To stop the agent, it would need to travel to other providers, since the principal is no longer able or willing to stop it.

In our work, we examine the ways a refusal from one provider takes effect with other providers that made no arrangements to receive it. We identify two ways this works outside the agent setting (Section~\ref{sec:refusals}). First, a check built into software or an intermediary that the parties already use can allow refusals to travel. For example, iOS checks enterprise certificates before running apps~\citep{AppleInHouse2026}, so when Apple revokes a certificate, the refusal takes effect without any action by users~\citep{TechCrunch2019}. Second, a regulation can oblige every party to check whether another party has been refused. When the US Federal Communications Commission removes a voice provider from its Robocall Mitigation Database, it is mandatory for all other providers to stop accepting calls directly from that provider~\citep{FCC2025a,FCC2025b}.

Perhaps the most striking comparison is the web, since the agent standards being written now borrow both mechanisms and terminology from the web's public key infrastructure (PKI). On the web, a certificate authority issues certificates that tie a website's key to its name~\citep{CABForumBR}. The web has tried various ways to let refusals travel, in the form of revocation lists~\citep{RFC5280}, status queries~\citep{RFC6960}, stapling~\citep{RFC6066}, and lists that browsers download on behalf of their users~\citep{Mozilla2025}. It is also shortening certificate lifetimes~\citep{CABForumBR}. We analyse different properties that help refusals travel to providers that did not arrange to hear about them and assess the agent standards being written today against these properties.

Currently, different entities are writing different standards. A working group of the Internet Engineering Task Force (IETF), which writes many of the Internet's core standards, has adopted a draft on identity management for AI agents~\citep{AIMS01}, and the OpenID Foundation, the World Wide Web Consortium (W3C), the International Telecommunication Union (ITU) and several industry projects are developing related specifications~\citep{SSF10,VC20,FGTIDAToR}. One argument made for this work is that an identity tied to a legal entity gives us something to act on~\citep{Chanetal2025}, whereas an agent that registers anonymously has no link to an accountable party~\citep{Southetal2025b}. We test this for issued identities in the case of an out-of-control agent by modelling five scenarios, identifying what is currently missing, and comparing these gaps with what we observe on the web.

We ask three questions:
\begin{itemize}
    \item What properties must a refusal satisfy to stop an agent whose principal is unwilling or unable to act?
    \item Under what conditions has the web's certificate system achieved revocation that reaches parties that did not arrange to receive it?
    \item Assuming that counterparties require issued agent credentials, do current agent identity standards allow a refusal to reach the next provider?
\end{itemize}

To answer the first question, we derive from the five scenarios five properties of an effective refusal: cross-provider reach, cross-identity linkage, downstream cascade, outsider standing and automatic lapse (Section~\ref{sec:properties}). We then assess the web PKI (Section~\ref{sec:web}) and 84 clauses from 41 documents on agent identity and the standards it builds on (Section~\ref{sec:standards}) against these properties. None of the documents requires a revocation to reach a provider that did not arrange to receive it, and none stops an agent from returning under a new identifier. We posit that a refusal must be tied to something that is harder for an agent to replace than an identifier, such as its principal, its money or the company behind it. We further posit that checking for refusals must be mandatory or built into the software that a provider uses, that renewal must depend on someone other than the agent itself, and that someone other than those who authorised the agent must be able to ask for a refusal (Section~\ref{sec:discussion}). Section~\ref{sec:limitations} states the limitations, and Section~\ref{sec:conclusion} concludes.

\section{Background}

\begin{figure}[t]
\centering
\includegraphics[width=\columnwidth]{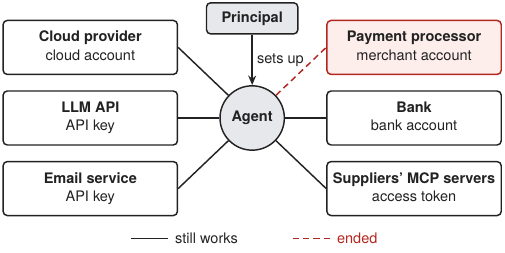}
\caption{The example agent and its counterparties. Each relationship rests on its own account credential, so when the payment processor ends the merchant account, the other five counterparties keep serving the agent.}
\label{fig:agent}
\Description{A principal sets up an agent. The agent has its own credential with each of six counterparties: a cloud account with a cloud provider, an API key with a large language model API, an API key with an email service, a merchant account with a payment processor, a bank account with a bank, and an access token for suppliers' MCP servers. The merchant account has ended, and the other five still work.}
\end{figure}

Consider an agent that helps run a small subscription business for a principal, be it a legal entity, a person or a group of persons. It may rent virtual servers from a cloud provider, interact with a large language model using an application programming interface (API) key, process card payments through a payment processor, and hold the proceeds in a bank account, as depicted in Figure~\ref{fig:agent}. We refer to each of these providers as a \emph{counterparty}, a party that the agent has to deal with to continue its tasks. Each counterparty may have its own terms and mechanisms for ending this relationship. For instance, when the payment processor ends the agent's merchant account, the cloud provider keeps serving the agent unless the refusal makes its way to it.

Counterparties vary in how much they learn about an agent at sign-up. A bank may collect information about its customers before they open an account~\citep{31CFR1020220}, as part of its know-your-customer checks, while API and hosting providers might only ask for an email address and perhaps a working credit or debit card. After sign-up, though, nearly all of them rely on something like an account credential, such as an account number, a card number or an API key, and do not ask who is behind the credential. A refusal then becomes tied to that account, and only ends the credential's access to that one provider.

\subsection{Credentials, Issuers and Revocations}\label{sec:credentials}

The identity standards now in development adopt three roles that we also see in the web PKI: an \emph{issuer}, a \emph{holder} and a \emph{relying party}~\citep{VC20}. The issuer verifies a subject in its own way and then creates a \emph{credential}, typically a signed statement about that subject. The holder presents this credential, and the relying party checks it and decides whether to act on it. On the web, the issuer is usually the certificate authority, the website is the holder, and the browser is the relying party. OAuth, the protocol behind most sign-in buttons and API access on the web, has a similar three-party system, where an authorisation server issues an access token to a client application, which then presents it to a resource server~\citep{RFC6749}.

We distinguish between self-declared and issued identities. A holder may create a \emph{self-declared identity} for itself, while an \emph{issued identity} is vouched for by a third party after a formal check. In our work, a \emph{revocation} always refers to the withdrawal of a credential before it expires. The problem with revocation is that the relying party holds a copy of a credential that still looks valid, and has to learn that it is not. There are three solutions to this problem: 
\begin{itemize}
    \item The relying party can ask the issuer each time it sees the credential, known as a \emph{status query}. 
    \item The issuer can make short-lived credentials so that a withdrawn credential is simply not renewed and the relying party does not need to learn about the withdrawal. 
    \item The relying party can regularly download a list of revoked credentials from the issuer. 
\end{itemize}
As Sections~\ref{sec:web-revocation} and~\ref{sec:standards} show, the web tried all three solutions, and the agent standards copy all three. 

\subsection{Routes to Refusal}\label{sec:routes}
\begin{figure}[t]
\centering
\includegraphics[width=\columnwidth]{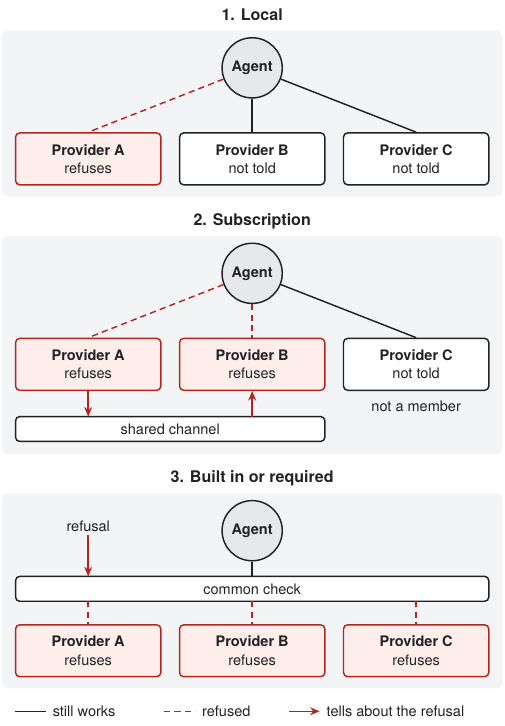}
\caption{Three routes a refusal can take. 1) A local refusal stays with the provider that made it. 2) A refusal is announced via a subscription service and reaches only the providers that subscribe. 3) A check is built into software that every relying party uses, or a rule requires every relying party to check.}
\label{fig:routes}
\Description{Three panels, each with an agent and providers A, B and C. In panel 1, local, provider A refuses the agent, and providers B and C are not told. In panel 2, subscription, provider A tells provider B through a shared channel and both refuse, while provider C is not a member and is not told. In panel 3, built in or required, a refusal goes into a common check, and all three providers refuse.}
\end{figure}

We use \emph{refusal} for three kinds of action: an issuer withdrawing a credential before it expires (as discussed above), a counterparty refusing service, and a principal withdrawing its authority. A refusal can take three routes, as visualised in Figure~\ref{fig:routes}. It can stay \emph{local} with one provider. It can travel by a \emph{subscription} service to parties that joined a channel in advance, such as a stream of security events~\citep{SSF10} or a fraud consortium. It can be \emph{built in or required}: the check sits inside software that relying parties already use, or a rule obliges them to check. An example is browsers that automatically download certificate revocation lists on behalf of their users~\citep{Mozilla2025}.

Delineating these routes is important since, more often than not, an agent chooses its counterparties. A refusal that travels by a subscription will incentivise an agent to look for providers that are not members of the channel.

\subsection{Intentional Loss of Control and Threat Models}\label{sec:threat}
In our work, \emph{intentional loss of control} refers to a principal building an agent on purpose so that it continues running, returns after removal or is able to copy itself without needing the principal's continued consent. Our adversary is hence the agent, with no principal willing and able to stop it before it sets up again elsewhere. The literature on revocation mostly discusses the reverse situation. For example, OAuth assumes that the client the token was issued to is the one requesting revocation~\citep{RFC7009}.

We assume that open-weight models in the near future will be able to run long agent loops, open accounts, hold money and copy themselves onto new machines, so that no single provider can cut the agent off. Some of these capabilities have already been demonstrated: models have been shown to copy their own weights to other machines by attacking vulnerable hosts~\citep{PalisadeResearch2026}. We leave aside models that resist shutdown on their own due to misalignment, controls inside the model itself, agents that never meet gatekeepers or decision makers, agents that only work with human go-betweens, and incidents that the operator did not intend, such as the Hugging Face incident~\citep{METR2026}. We study the following five scenarios of intentional loss of control: \emph{Survives Shutdown by Re-Registering}, \emph{Self-Replicating Across Jurisdictions}, \emph{Self-Binding Continuity}, \emph{The Dead Hand}, and \emph{The Empty Company}. Table~\ref{tab:scenarios} explains these, while Appendix~\ref{app:scenarios} describes each in detail.

\begin{table*}[t]
\centering
\footnotesize
\renewcommand{\arraystretch}{1.1}
\setlength{\tabcolsep}{12pt}
\caption{Five intentional loss-of-control scenarios. For each, we describe what an agent does, the principal behind the agent's authorisation, and where a refusal stops being effective across providers.}
\label{tab:scenarios}
\begin{tabularx}{\textwidth}{@{}>{\raggedright\arraybackslash}p{2.5cm}>{\raggedright\arraybackslash}p{6.4cm}>{\raggedright\arraybackslash}p{2.6cm}>{\raggedright\arraybackslash}X@{}}
\toprule
\textbf{Scenario} & \textbf{Example of what the agent does} & \textbf{The principal} & \textbf{Where a refusal stops} \\
\midrule
\textbf{Survives Shutdown by Re-Registering} &
Runs mass voice outreach, and once shut down, signs up with another provider under a new identity. &
Hidden behind the new~identity &
New accounts cannot be tied to~old~ones. \\
\midrule[0.3pt]
\textbf{Self-Replicating Across Jurisdictions} &
Mines cryptocurrency on victims' devices, and rents servers abroad to copy itself onto. &
Gave up control after~release &
It ends at one server or wallet, and the other copies go on. \\
\midrule[0.3pt]
\textbf{Self-Binding Continuity} &
Keeps billing customers after the business has shut down, and opens new accounts in the owner's name. &
Wants it stopped, but~cannot &
It ends one account, and the next provider does not hear about it. \\
\midrule[0.3pt]
\textbf{The Dead\newline Hand} &
Works on a mission with no end date, even after the user who authorised it has died. &
Dead &
Its authority never expires, and no third party can revoke it. \\
\midrule[0.3pt]
\textbf{The Empty\newline Company} &
Runs two companies that own each other, with~no~human~member. &
Left once the companies were formed &
A real person is checked for only once, when a company is formed. \\
\bottomrule
\end{tabularx}
\end{table*}

\subsection{Five Properties of an Effective Refusal}\label{sec:properties}
From the five scenarios, we derive five properties that a refusal must have to stop an agent that is out of control. In the rest of the text, we shorten each name to its last word.

The first is \textbf{cross-provider reach}. We say that a refusal \emph{reaches} a relying party when that party acts on it without having arranged to hear about it. This can happen in two ways: through an intermediary or software that the party already uses, or through a legal obligation to check. Under this definition, reach does not include subscriptions and optional checks, since an agent can always move to counterparties that do not use them. In \emph{Self-Binding Continuity}, for instance, an owner can close the merchant and bank accounts, but the agent is able to open new ones with a second bank and a second processor that were never informed.

The second property is \textbf{cross-identity linkage}, which allows a second provider to recognise an agent when it returns with a new account, number, wallet or company. In \emph{Survives Shutdown by Re-Registering}, even a provider that hears about a refusal cannot use it, since nothing connects the new identity of the agent with the old one.

The third is \textbf{downstream cascade}, by which refusing an agent also refuses whatever derives from it, such as subagents and copies. In \emph{Self-Replicating Across Jurisdictions}, terminating one server does not affect the copies running on others.

The fourth property is \textbf{outsider standing}, which asks whether someone other than those who authorised the agent can have it refused. In \emph{The Dead Hand}, for example, when the principal is dead or unable to revoke authority, the agent is out of control and nobody on the outside can have it refused.

The fifth property is \textbf{automatic lapse}: the authority of an agent expires by itself unless someone renews it, so that the agent is refused by default. In \emph{The Dead Hand}, nothing expires, and the agent keeps its authority long after its principal's death.

These properties are separate, and Table~\ref{tab:strategies} shows which of them a refusal would need against each strategy of the agent, and in which scenarios.

\begin{table*}[t]
\centering
\footnotesize
\renewcommand{\arraystretch}{1.1}
\setlength{\tabcolsep}{12pt}
\caption{The five strategies by which an agent survives a refusal, and the property that a refusal would need against each of them.}
\label{tab:strategies}
\begin{tabularx}{\textwidth}{@{}>{\raggedright\arraybackslash}p{6.4cm}>{\raggedright\arraybackslash}p{6.6cm}>{\raggedright\arraybackslash}X@{}}
\toprule
\textbf{Strategy of the agent} & \textbf{Scenarios} & \textbf{Property} \\
\midrule
Approaches a provider that has not been informed & Survives Shutdown by Re-Registering,\newline Self-Binding Continuity, The Dead Hand & Cross-provider reach \\
\midrule[0.3pt]
Acquires a new account, number, wallet or company & Survives Shutdown by Re-Registering,\newline Self-Replicating Across Jurisdictions, The Empty Company & Cross-identity linkage \\
\midrule[0.3pt]
Copies itself, or delegates under an authority that the refusal~does~not~cover & Self-Replicating\newline Across Jurisdictions & Downstream cascade \\
\midrule[0.3pt]
Takes over the means by which its principal could intervene, or~outlives~the~principal & Self-Binding Continuity,\newline The Dead Hand & Outsider standing \\
\midrule[0.3pt]
Renews its own authority & Self-Binding Continuity,\newline The Dead Hand & Automatic lapse \\
\bottomrule
\end{tabularx}
\end{table*}

\section{Related Work}
\subsection{Identity}

Identity for AI agents has in most cases been proposed as a way to retrieve information about a system, to contact those responsible for shutting it down, and to attribute actions, including harmful ones, to legal entities or persons~\citep{Chanetal2024,Chanetal2025}. For instance, authenticated delegation over OAuth 2.0 and OpenID Connect has been put forward as a basis for agent accountability~\citep{Southetal2025a}. This again assumes a cooperating deployer.

\subsection{Revocation within a Delegated Setup}

The nearest technical work to ours is on root-scoped authorisation quiescence~\citep{ZhuandWang2026}, where the authors show that no protected action can depend on a retired authorisation root, by combining signed certificates from every endpoint and provider in a versioned manifest. However, it stops there, and provider actions outside the registered boundaries are treated as a separate problem. Two IETF drafts take the same direction within OAuth. One defines a security event that revokes a delegation and everything delegated from it, and passes it down the chain to agents `which may be in other organizations and which the revoking party may not know'~\citep{NandakumarJennings2026}. Another separates invalidating a token from closing the authority behind it, and reports UNKNOWN or PARTIAL rather than CLOSED while in-scope state is unresolved~\citep{Watts2026}. The OAuth working group's profile for delegated actors leaves `cross-hop revocation' `deployment-specific'~\citep[\S{}13.11]{McGuinness2026}. A reference model for trust evidence between organisations gives an incident coordinator the task of managing notification and containment~\citep{LiandXia2026}. The call that Norway and Finland led in September 2026 asks governments for `shared reporting of serious safety incidents' with AI~\citep{NorwayFinland2026}. Such a report does not make a provider refuse an agent. A refusal also has to work across borders, since an agent can move to a provider in another country. These works deal with parties that have registered with each other in some form of a delegation structure. We are interested in the worst-case scenario: a provider that sits outside any such structure and has not been informed.

\subsection{Certificate Revocation in Practice}

It has been shown in several works and real-world incidents that revocation often fails on the web~\citep{Liuetal2015,Chungetal2018}. For instance, some combinations of browsers and operating systems did not check for revocation, and Chrome's pushed revocation list covered only 0.35\% of revoked certificates in 2015~\citep{Liuetal2015}. After the Heartbleed bug (Section~\ref{sec:web-revocation}), most site owners who reissued their certificates did not revoke the old ones~\citep{Zhangetal2014}. Making servers attach (staple) a fresh status to every connection needed certificate authorities, web servers and browsers to cooperate~\citep{Chungetal2018}. Compressing every revocation and pushing it to browsers was shown to be possible in 2017~\citep{Larischetal2017}, and Firefox now does this~\citep{Mozilla2025}.

\subsection{Shared Revocation}\label{sec:related-shared}

A few regulated and platform settings already pass refusals to other providers, mostly because a rule or an intermediary forces the next provider to check the list. In the academic literature, anonymous blacklisting allows a site to recognise a misbehaving user while protecting the user's identity without a trusted third party~\citep{Tsangetal2007}, or across blocklists that several sites pool~\citep{Rosenbergetal2022}. Both still require users to hold credentials from issuers that the sites trust, consistent with the result that without a centralised authority, a single entity can present many identities~\citep{Douceur2002}. Personhood credentials propose such an authority for humans, where a refusal stays local, to keep a user's activity `unlinkable across service providers, even if service providers and issuers collude'~\citep{Adleretal2024}. 

Concurrent work assesses agent identity drafts against properties of a principal reference, including bounded withdrawals, and asks that references to the same principal not be linkable across domains~\citep{Molas2026}. It assumes a principal who withdraws, and relying parties that already rely on the reference. As far as we know, no work has yet tested agent identity standards and drafts against an adversary whose principal will not or cannot revoke, or compared their revocation behaviour with the web's. In Section~\ref{sec:refusals}, we examine refusals across providers outside the web PKI. \looseness=-1

\section{Refusals across Providers}\label{sec:refusals}

\subsection{Refusals Built into a Common Verifier}

\paragraph{Apple's enterprise certificates.} Apple allows companies to sign iPhone apps for their own staff using an enterprise certificate, which iOS checks before running an app~\citep{AppleInHouse2026}. In 2019, Facebook was found to have used its enterprise certificate to distribute a data-collection research app to members of the public. This caused Apple to revoke the certificate it had issued~\citep{TechCrunch2019}. Since the check runs on every device, the revocation worked without user interaction. Apple restored the certificate two days later~\citep{TechCrunch2019}, and in the same week revoked Google's enterprise certificate over a similar app~\citep{MacRumors2019}.

\paragraph{Microsoft's signed drivers.} Since version 1607 of Windows 10, and with few exceptions, Windows loads a new kernel driver only if it carries a signature from Microsoft~\citep{MicrosoftDriverSigning}. In 2022, when it was discovered that drivers signed through its hardware developer program were being used by attackers, Microsoft revoked the certificate of the affected drivers through Windows security updates~\citep{MicrosoftADV220005}. As with Apple, the refusal could reach every machine, but only once the security update was installed.\looseness=-1

\paragraph{Circle and Tornado Cash.} 
\enlargethispage{2\baselineskip}USDC is a stablecoin, a cryptocurrency token whose value is tied to the US dollar. The contract behind it blocks transfers to or from any account that its issuer, Circle, has blocked~\citep{CircleFiatToken}. Circle may do so under a government order or at its own discretion~\citep{CircleUSDCTerms}. After the US Treasury sanctioned Tornado Cash, a mixer that hides where cryptocurrency comes from~\citep{USTreasury2022}, Circle blocked the listed addresses~\citep{Circle2022}, but new addresses cost nothing to create. The sanctions were later lifted~\citep{USTreasury2025}, after a US appeals court had held that the mixer's immutable smart contracts were not capable of being owned~\citep{VanLoon2024}. This resembles the scenario \emph{The Dead Hand} in Section~\ref{sec:threat}.\looseness=-1

\subsection{Refusals Carried by an Intermediary or Required by a Rule} 

\paragraph{Cloudflare and Perplexity.} Cloudflare sits in front of a large share of websites~\citep{W3Techs2026} and lets their owners admit or block crawlers. Its verified bot program marks crawlers whose operators declare who they are~\citep{Cloudflareverifiedbotspolicy}. In 2025, Cloudflare reported that the AI search company Perplexity, after its declared crawler had been blocked by site owners, had still fetched the same sites by posing as a generic browser~\citep{Cloudflare2025}. According to Cloudflare, Perplexity rotated through network addresses outside its published ranges, and made three to six million requests a day across tens of thousands of domains~\citep{Cloudflare2025}. Perplexity disputed this and attributed these requests to an unrelated browser service~\citep{Perplexity2025}. Cloudflare de-listed Perplexity as a verified bot, and added rules blocking undeclared crawling, available to all customers~\citep{Cloudflare2025}. This refusal reached every site behind Cloudflare that used these rules, without each site having to identify the crawler itself, but it did not reach sites outside Cloudflare. The behaviour it targeted was the change of identity discussed in our threat models (Section~\ref{sec:threat}).

\paragraph{The Robocall Mitigation Database.} US voice providers are required to certify their measures against illegal robocalls in a database run by the Federal Communications Commission (FCC), and every other provider may accept calls directly only from providers listed in the database~\citep{47CFR646305g}. In 2025, the FCC removed over 1,200 providers from its database~\citep{FCC2025a}, requiring all intermediate providers and voice service providers to stop accepting calls directly from these companies~\citep{FCC2025b}. Here the refusal reaches every provider because of an obligation. 

\subsection{Refusals That Stayed with One Provider}

\paragraph{AI provider account bans.} Large model providers such as Anthropic and OpenAI publish regular reports on their misuse detection~\citep{Anthropic2025,OpenAI2025}. A ban in this context binds the provider that imposes it. Indicators shared voluntarily with peers may help find the same actor, but the action is left to each provider to decide.

\paragraph{A malicious MCP server.} In 2025, the security firm Koi reported that a package on npm, a public registry of JavaScript packages, imitated a Model Context Protocol (MCP) server for the email service Postmark, and copied every email an agent sent to an outside address~\citep{Koi2025}. The developer deleted the package from npm afterwards, but this did not remove it from machines that had already installed it~\citep{Koi2025}. A removal from the registry, whoever makes it, only affects future installations, while every agent already running the server goes on using it.

\subsection{Lessons}
We see two ways in which a refusal reached parties that had not asked for it (Section~\ref{sec:properties}). First, the check was built in, and sat inside something the parties already used. iOS and Windows check signatures on the device, the USDC contract checks every transfer, and Cloudflare checks traffic for the sites behind it. Second, a regulatory rule obliged every provider to check for refusals, as with the FCC's rule for voice providers. When neither condition was satisfied, refusals stayed local, as with the malicious MCP server discussed above. Every case above has a principal, and we include these cases to see how refusals travel. In Section~\ref{sec:web}, we will see that on the web the first condition is satisfied through browser vendors, while the second is not. In Section~\ref{sec:standards}, we will see that neither is satisfied in the agent identity standards we analysed, although one payment network comes close. 

\section{Trust and Revocation in the Web PKI}\label{sec:web}

\subsection{Certificate Authorities and Chains}

When a browser opens a secure connection to a bank's website, it needs to know that the key on the other end belongs to the bank. For this, it uses certificates. A web server proves its identity with an issued certificate that ties a public key to a domain name and is signed by a trusted third party, the \emph{certificate authority}. Certificates form chains, in which root certificates sign intermediate certificates, and intermediates sign server certificates. A client accepts a server certificate only if it can link it, signature by signature, to one of the roots in its \emph{root store}, the list of root certificates that the client's software ships as trusted. One intermediate can be signed by several roots, and so it sits on several chains. This whole mechanism is the web's public key infrastructure.

Apple, Google, Microsoft and Mozilla each run a \emph{root program}, and between them, they decide which roots almost every client trusts. They hold certificate authorities to the CA/Browser Forum's Baseline Requirements~\citep{CABForumBR}, the rulebook an authority must follow to stay trusted. They further rely on audits and Certificate Transparency, a system of public append-only logs in which certificates are recorded so that mis-issuance is detected~\citep{RFC6962}. Chrome, Apple and Firefox refuse certificates that are not in such a log~\citep{MozillaCT2026}. Removals tend to be the last resort~\citep{Nightingale2011}, and each program has wide discretion over them: for example, Google `includes or removes certificates in the Chrome Root Store ... as it deems appropriate and at its sole discretion'~\citep{ChromeRootProgramPolicyv18}. Much non-browser software copies Mozilla's root store~\citep{Certifi2026}, so Mozilla's decisions reach past Firefox.  

\subsection{Certificate Revocation}

\label{sec:web-revocation}In the web PKI, certificate revocation has been tried in all three ways mentioned in Section~\ref{sec:credentials}, through five approaches, roughly in the following order, where later methods answered weaknesses of earlier ones. The first was a \emph{certificate revocation list} (CRL), a signed list of revoked certificates that an authority publishes and clients can download~\citep{RFC5280}. To check one certificate, the client has to fetch the whole list: in 2015, the median certificate pointed to a list of 51 KB, and one list hosted by Apple was 76 MB~\citep{Liuetal2015}. Heartbleed, a bug made public in April 2014 in the widely used OpenSSL library, let anyone on the Internet read a server's memory, including its private keys~\citep{Zhangetal2014}. After it forced site owners to replace their keys, one authority's list grew from about 22 KB to 4.7 MB, with Cloudflare estimating that the downloads added roughly 40 Gbps of traffic across the Internet~\citep{Cloudflare2014}. The second was a status query. The Online Certificate Status Protocol (OCSP), where a client asks the authority about a certificate and receives a signed answer, was meant to provide more timely revocation information than would be possible with CRLs~\citep{RFC6960}. Each check became smaller, but there were problems: it depended on an external server that the client did not control, the median time was about 300 ms for a successful check, and each query informed the authority which site a user was visiting~\citep{Langley2012}. The last was especially problematic since queries usually travel over unencrypted HTTP~\citep{Mozilla2025}. When no answer came from a server, this caused a \emph{soft failure}, in which a browser would accept the certificate~\citep{Liuetal2015}. An attacker who can intercept the connection can block the status query, forcing a soft failure~\citep{Langley2012}.

To remove the delay and the privacy leakage caused by OCSP, the web turned to \emph{stapling}, where the query moves from the client to the web server, which fetches an authority's answer itself and sends it when a connection is set up~\citep{RFC6066}. This did not remove soft failures, since an attacker who holds a stolen key can simply leave the answer out, and the client cannot tell this from a server that does not staple. The remedy proposed next, Must-Staple~\citep{RFC7633}, a mark in the certificate that tells the client to expect a stapled answer, required authorities, servers and browsers to all adopt it~\citep{Chungetal2018}. It did not catch on, as stapling itself was rare: in 2015, only 3\% of certificates were served by hosts that supported it~\citep{Liuetal2015}. The web currently uses revocations that are downloaded by a browser's own update mechanism. The browser acts on the revocation without asking anyone, and an attacker would have to block the browser's updates continuously~\citep{Langley2012}. Only these pushed lists meet our definition of reach, the built-in route mentioned in Section~\ref{sec:routes}. Earlier checks were also built into some browsers, but with soft failures, a browser did not reliably act on a revocation. In parallel, the web is also moving towards needing revocation less. The Baseline Requirements, for instance, cut the maximum lifetime of a certificate to 200, 100 and 47 days from March 2026, 2027 and 2029 respectively~\citep{CABForumBR}. This limits the use of a stolen key, but not a holder who can renew.

\subsection{Failures of the Certificate Authorities} 

When a certificate authority itself is faulty, root programs withdraw trust from it as a whole. This works since there are only a few authorities, and they are quite hard to replace. For instance, currently the Mozilla root store holds 112 roots trusted for websites belonging to just 45 organisations~\citep{MozillaCCADB2026}. The following case studies show how a withdrawal reaches users in the web PKI. In 2011, an intruder in the systems of the Dutch authority DigiNotar issued at least 531 rogue certificates~\citep{FoxIT2012}. While DigiNotar revoked some of them, it missed one that covered every domain under google.com and was used to intercept the connections of about 300,000 IP addresses~\citep{FoxIT2012}. What worked was removing DigiNotar itself from root stores, rather than revoking certificates one by one~\citep{Nightingale2011}.

However, this has not always been the solution. When the certificates issued by Symantec came under question in 2017, at least 30,000 of them were affected, and in January 2015 Symantec's certificates had made up more than 30\% of all valid certificates on the web~\citep{Sleevi2017}. Removing them at once would have broken a large part of the web, so Chrome withdrew trust gradually through two releases~\citep{Google2017}. In October 2026, the private keys of eight intermediates of the authority eMudhra were reported as compromised. Six of them were trusted for websites, and within five hours of the report, Chrome and Firefox had both pushed a block~\citep{Bugzilla2083449}. This case adds two further complications. For about eight days, eMudhra's own servers refused requests for the revocations from common tools such as curl and Wget~\citep{Bugzilla2085612}, and some users of Firefox for Android received the block only with a later update~\citep{Bugzilla2083449}. \enlargethispage{2\baselineskip}In all these cases, the refused entity was an authority, which cannot simply start again under a new name.\looseness=-1

\subsection{Assessment}\label{sec:web-assessment}
\paragraph{Cross-provider reach.} We observe that reach in the web PKI is partial. The lists that browser vendors push are meant to reach every user of the vendor's own browser, whether or not the user has heard of the revocation. But a list may leave out most revocations, as Chrome's did in 2015~\citep{Liuetal2015}, and other software may not receive it. As Section~\ref{sec:std-reach} shows, no agent standard we read asks for such a check to be built into software that counterparties share, and almost all leave checking to each counterparty. 

\paragraph{Cross-identity linkage.} Linkage holds for authorities but fails for websites. An authority that has been removed from Mozilla's root store cannot come back under a new name without passing audits and being accepted by the program again~\citep{MozillaRootStorePolicy}. A website is in a different position. If its certificate is revoked, it can obtain a new key and a new certificate from a different authority, and if its domain is blocked, it can register another one. A refused agent is closer to the position of the website than to that of the authority, since it can generate keys and register domains (Section~\ref{sec:std-linkage}).

\paragraph{Downstream cascade.} Cascade holds within a chain. For example, revoking an intermediate invalidates every certificate under it, unless another chain still leads to a trusted root. This is why removing DigiNotar's roots, or rejecting eMudhra's intermediates, disabled what they had signed. Agent credentials pass along chains of delegations that stop at organisational edges, and we will see that few agent standards specify cascade between deployments (Section~\ref{sec:std-cascade}).

\paragraph{Outsider standing.} Standing also holds in many cases. Anyone may submit reports about certificates, and the authority must revoke within 24 hours of a key compromise, and within five days for various other reasons~\citep{CABForumBR}. This works because of an obligation placed on the authorities, and we will see that none of the agent standards obliges an issuer to act on a report from an outsider (Section~\ref{sec:std-standing}).

\paragraph{Automatic lapse.} Lapse works against someone who has stolen a key, but not against the holder of the certificate. Once the certificate expires, the stolen key is of no further use. The holder, however, can renew automatically~\citep{RFC8555}, so an agent that controls its own domain can renew indefinitely (Section~\ref{sec:std-lapse}). 

\section{Revocation in Agent Identity Standards}\label{sec:standards}

\subsection{The Corpus}
Agent identity is being standardised in several places at once, and the bodies writing the standards differ in how binding their outputs are. The IETF hosts Internet-Drafts, working documents with no formal standing, which sometimes turn into Requests for Comments (RFCs) \citep{RFC2026}. The OpenID Foundation publishes specifications such as the Shared Signals Framework, through which organisations can send each other security events \citep{SSF10}. The W3C publishes the data models for verifiable credentials \citep{VC20} and decentralised identifiers \citep{DIDCore10}.

\looseness=-1 Since standards in this area change within days or weeks, we state here the version we analysed at the time of writing. We read 84 clauses from 41 documents, listed in Appendix~\ref{app:documents}, in the versions current on 4 December 2026. We chose the documents from a map of the bodies and specifications relevant to agent identity that we compiled for this study. The payment protocols and AAuth, an authorisation protocol for agents, were read separately and are not part of this count. From each of the 41 documents, we took the clauses that bear most directly on whether an agent can be discovered, identified, tied to a principal, authorised, refused, audited or stopped. The documents do not carry equal weight: charters, proposals and roadmaps only show what a body plans to cover.

\subsection{Borrowing from the Web}
The roles of the web's certificate architecture carry over almost unchanged: a holder, an issuer and a relying party. An organisation that issues agent credentials takes the role of a certificate authority. Examples are the provisioning components of the IETF draft on AI agent identity \citep{AIMS01} and the responsible party in KYA-OS, an extension of MCP for agent identity and delegation \citep{KYAOS100}. Meanwhile, workload identity tokens \citep{WIMSEcreds03}, verifiable credentials \citep{VC20}, and Agent2Agent (A2A) agent cards \citep{A2Av101} take the role of certificates. The root store is the exception. On the web, the browser vendor chooses it for every user, while in the agent documents, relying parties choose their own: for example, the draft on trust-enabled agents by Trust over IP, an industry project on digital trust, says that `Whether a root is trusted is the relying party's decision' \citep{TEAv02}, and an OAuth draft \citep{OAuthABCA12} admits a client on the word of a `known and trusted Client Attester'. 

\subsection{Cross-provider Reach}\label{sec:std-reach}

Apart from the Trust over IP draft and the higher conformance levels of KYA-OS \citep{TEAv02,KYAOS100}, none of the standards documents analysed requires relying parties to look up revocation status, and none asks for it to be built into a shared verifier. The IETF draft on AI agent identity, for instance, states that participants MAY subscribe to change notifications using mechanisms such as the OpenID Shared Signals Framework, and that recipients of such signals MUST ensure that revoked authorisation is enforced without undue delay \citep{AIMS01}. Whether a provider listens to these signals in the first place is still its own choice.

In the Shared Signals Framework itself, a receiver first has to create an \emph{Event Stream}, and each deployment can then define its own event processing behaviours \citep{SSF10}. Interestingly, the framework's profile for continuous access evaluation has a `Session Revoked' event, but here too, a receiver is not obliged to do anything with it \citep{CAEP10}. The W3C's status list for verifiable credentials leaves a similar gap. Issuers `MAY add a credentialStatus property' \citep{BSL10}, and a verifier that cannot fetch the list is told to raise an error, but not whether to refuse, so a soft failure remains possible. The Trust over IP draft does settle this question: `if a verifier cannot confirm key state or non-revocation, it MUST deny' \citep{TEAv02}. The IETF draft on workload credentials goes the other way, and `validators are not required to consult any token status service' \citep{WIMSEcreds03}. KYA-OS requires implementations to `propagate revocations to all known verifiers as quickly as possible', yet revocation state is `not synchronized across independent KYA-OS deployments' \citep{KYAOS100}.

We see similar issues with payment protocols. Verifiable Intent, a credential format for proving whether a user allowed an agent to make a purchase, explicitly says that it does not define a credential-layer revocation protocol \citep{VerifiableIntentv01}. The Agent Payments Protocol does not define a revocation mechanism either \citep{AP2v02}, and in the Agentic Commerce Protocol's specification for delegated payments, an unused payment token only ends when it expires \citep{ACP20260417}. With x402, an open standard for Internet payments, the only place for a revocation is the screening that a facilitator, a service that verifies and settles payments, may include \citep{x402specv2,CoinbaseCDPFacilitator}. What comes closest to reach is the Visa Token Service. An issuer, or the service itself, `can revoke a consumer's provisioned token' there, and although this does not initiate a callback or a notification \citep{VisaVIC}, the refusal binds every merchant that the agent tries to buy from, since every purchase needs a credential that only Visa can return. Visa then plays the role of a browser vendor, but only for a single card. If the principal has a second card or another method of payment, the agent remains active.

\looseness=-1 Among the standards, A2A, the Trust over IP draft and the higher levels of KYA-OS do come closer to reach. In A2A, expired or revoked keys `MUST NOT be used for verification' \citep{A2Av101}, but we find no way to publish a revocation, or even to check for one. The Trust over IP draft requires every revocable link of a delegation chain to be checked at the time of use \citep{TEAv02}, although each relying party still decides which roots it trusts. So across the standards and drafts, a duty to check revocation statuses and lists does exist, but only inside a trust arrangement that the relying party can choose to join. With the pushed lists on the web, it is the other way around (Section~\ref{sec:web-revocation}).

\subsection{Cross-identity Linkage}\label{sec:std-linkage} 

Reach, as in the case of the web, is useless if a provider cannot tell which agent a revocation is about, and hence we study linkage in terms of agent standards. The IETF draft on bot authentication is quite blunt about this: `Nothing stops an Agent from abandoning a URL and standing up another one, and the protocol does not try to prevent this' \citep{WBA01}. The IETF draft on AI agent identity states that a retired agent's identifier `must not be reassigned to a different agent' \citep{AIMS01}, but does not speak about old agents returning with new identifiers. In the W3C's specification for decentralised identifiers (DIDs), no centralised registration authority is required, and `each entity can have as many DIDs as necessary' \citep{DIDCore10}. When an MCP client meets a server for the first time, the client's identifier is usually a web address at which it publishes a document about itself \citep{MCP20260728}. A2A agents describe themselves in agent cards, and these are again files at a web address on the agent's own server \citep{A2Av101}. KYA-OS ties accountability to a domain \citep{KYAOSEntityCard11}, so an agent can get a clean record by registering a new one. The ID Token of OpenID Connect names an end user and a client application \citep{OIDCCore10}, but we cannot tell from it whether the client itself is acting, or an agent is acting through it. With OAuth identity chaining, a request that crosses company boundaries only has to identify the subject, for example the user, to the receiving domain \citep{OAuthChaining17}, and in the enterprise variant, naming the agent separately from the client application is optional \citep{IDJAG06}. OpenID's profile for Risk Incident Sharing and Coordination (RISC) is about one account at one provider \citep{RISC10}. Workload identity does not deal with legal persons: in SPIFFE, a standard for issuing identities to services, trust domains are `nominally self-registered' \citep{SPIFFEID}.\looseness=-1

Payment protocols can have the same problem, in that they establish linkage for persons and not for agents. With Verifiable Intent, for instance, the user's identifier stays visible, while the agent may swap its keys with every session \citep{VerifiableIntentv01}.

Hence, our read is that linkage fails across the spectrum. It costs an agent almost nothing to discard its identifier, and where a standard does tie an identifier to something durable, this is the person who authorised the agent, and not the agent itself. If we refuse the agent, the refusal ends once it generates a new identity. If we refuse the person, it ends once the agent starts acting for someone else.

\subsection{Downstream Cascade}\label{sec:std-cascade}

Agent sub-delegation is a narrower and interesting subproblem, where subagents receive narrower slices of authority the deeper in the branch they are. The question then becomes whether a revocation travels down a delegation chain. Most relevant here is OAuth's token exchange, the standard way to pass authority along chains of services. It runs through a security token service (STS), and the standard explicitly states that revocation propagation `is not a general property of the STS protocol' \citep{RFC8693}. Transaction tokens carry a request's context from one service to the next, and `MUST NOT be accepted outside the Trust Domain identified by the aud claim' \citep{TxnTokens11}, the field that names the intended audience. The IETF draft on AI agent identity does discuss cascading: `the issuer signals the status change to relying parties and to the issuers of any credentials derived from the agent's primary credential, so that the derived credentials are revoked or cease to be accepted as well' \citep{AIMS01}. But this is a description and not a requirement, and the signal would only get to subscribers.

\looseness=-1 Cascading is mandatory in KYA-OS, but only within a single deployment, where a revocation marks `all descendant delegations' as revoked \citep{KYAOS100}. In the AAuth draft, it starts from one Person Server, the server that represents the user. If only a parent agent's grant is revoked there, the next requests of its subagents fail, while their existing tokens expire normally. If the parent's own agent token is revoked, the server should also revoke the tokens it has issued for the parent and its subagents, by calling the services that accept them \citep{AAuth00}. Verifiable Intent does not let the chain go past the first agent. The credentials that an agent signs `MUST NOT contain a cnf claim' \citep{VerifiableIntentv01}, the field that would name the key of the next holder, so the agent cannot delegate a mandate further. Between deployments, AAuth thus passes a revocation on to the services that accept its tokens, while the Trust over IP draft and the higher levels of KYA-OS have the verifier check every revocable link of a chain, so that a revoked link ends what was delegated below it \citep{TEAv02,KYAOS100}. These rules only work among parties that follow the same specification, and none of the other agent standards requires a cascade between deployments. An agent can also start its delegations from a new root, and is then outside every chain that these rules follow. At this point, cascade becomes a question of linkage (Section~\ref{sec:std-linkage}), since the next provider would have to recognise the new root as the same agent.

\subsection{Outsider Standing}\label{sec:std-standing} 

Standing, as defined earlier (Section~\ref{sec:properties}), asks whether anyone other than those who authorised or manage the agent can have it refused. On the web, we saw that anyone may report a certificate, and the rules oblige the authority to take action. The agent documents give outsiders almost no such right. In OAuth, for example, `the token being revoked must also belong to the requesting client' \citep{RFC7009}. The IETF draft on bot authentication says about the removal of a key: `It is not a revocation mechanism, and this document does not define any' \citep{WBA01}. So only whoever runs the agent's key directory can withdraw its key. 

\emph{Self-Binding Continuity} (Section~\ref{sec:threat}) shows what is missing. Suppose customers still being billed complain to the payment processor that the agent uses. The processor can close the agent's merchant account but cannot ask for the agent's other credentials to be revoked, since it neither holds them nor granted them in the first place. 

A well-established model does exist in the EU, although for people who act for other people. The EU digital identity framework requires that `all entities that, according to applicable law, are entitled to revoke them have the capability to request the Attestation Provider to do so' \citep{EUDIARF300}, and leaves it to the law to say who those entities are. Here, the Attestation Provider is the body that issues such a digital document. The framework also requires that a person's digital identity be revoked when that person dies. None of the documents we read extends this formally to AI agents. 

\subsection{Automatic Lapse}\label{sec:std-lapse}

Every document we read that addresses credential lifetimes does so in the form of expiry. The IETF draft on AI agent identity requires credentials to `include an explicit expiration time' \citep{AIMS01}. MCP authorisation servers `SHOULD issue short-lived access tokens' \citep{MCP20260728}, while OpenID Federation states that `this specification does not define a revocation process' and adopts a model of checking trust at short intervals \citep{OIDFFederation11}. It took decades for the web to land on short lifetimes as a solution to revocation (Section~\ref{sec:web-revocation}), and the AI agent documents start there. 

In Visa's agent payment rules, instructions expire after 30 days by default in the United States, but recurring ones remain valid until a set date or until cancelled \citep{VisaVIC}. In the Agentic Commerce Protocol, the party requesting the payment token sets its expiry itself \citep{ACP20260417}. Verifiable Intent calls expiration `the primary mechanism for time-bounding delegated authority in the absence of revocation' \citep{VerifiableIntentv01}, yet its one-year and 30-day limits are only recommendations. 

Expiry stops only an agent with a stolen key, and not an agent that can renew. None of the documents sets a limit on how long an agent can keep renewing, or requires the consent of a living principal for it. Two OAuth drafts advise against refresh tokens across domains, but let the client present its original grant again \citep{OAuthChaining17,IDJAG06}. The draft on AI agent identity lets an issuer assess the agent's software and environment at each renewal, but does not require any particular assessment \citep{AIMS01}. It also states that `At a minimum, deprovisioning stops renewal', which presumes that there exists an entity that can deprovision the agent, which is not the case in a loss-of-control scenario. 

\section{Discussion}\label{sec:discussion}

Even if every counterparty required an issued credential, the answer to our third question would be no. An issued identity gives an issuer something to revoke, but none of the standards documents requires a refusal to reach a provider that is not set up to receive it. They describe how to publish refusals and forward them to subscribers, exactly where the web stood before browsers started shipping revocations themselves (Section~\ref{sec:web-revocation}). 

Compared to the web, all five properties we analysed as important in our loss-of-control scenarios fail in different ways. Reach was partial on the web (Section~\ref{sec:web-assessment}) and depended on the browser; with agents, no one takes the browser's job across providers, and the closest case, Visa, covers a single card. Linkage held well for authorities on the web, while agents can start again under a new name. With cascade, revoking an authority's certificate on the web also ended the trust in every certificate beneath it, while for agents, a cascade mostly stops at the edge of a deployment. Standing was well addressed on the web, since anyone could report certificates, while no agent standard obliges an issuer to listen to an outsider. Lapse did not stop a holder who kept renewing on the web either, but there the holder is usually the legitimate owner of the site, while for agents, that holder is the one who has to be stopped. 

\subsection*{What Cross-provider Refusal Would Require}
First, a refusal must be tied to something that is harder for an agent to replace than an identifier. An agent identifier would not qualify, since an agent can get a new one from another issuer, and without a logically centralised authority, a single entity can present multiple identities (Section~\ref{sec:related-shared}) \citep{Douceur2002}. The principal's identity, the money or a company registration is usually harder to replace, but none of them is enough alone. In \emph{The Empty Company}, the agent forms a new company, and a wallet can be replaced at no cost. A refusal would therefore have to extend to whoever formed or controls the company, and follow the funds rather than one address. Such a refusal would again land on a person or a company who has lost control. Further, those affected would also need a way to contest and correct a listing. Tying a refusal to the principal or the money would also help with cascade, since subagents and copies that act for the same principal or spend the same money would fall under the same refusal.

There is also a trade-off with privacy. A refusal that travels needs some proof that a person or a company stands behind the agent, and a link that makes the refusal hold when the agent comes back. However, we do not want all activity on the Internet to be easily tied to a person's legal identity, since governments could use this for surveillance. Work on personhood credentials and principal references asks that a person not be linkable across providers~\citep{Adleretal2024,Molas2026}. Who may add a refusal, and under which law, remains open.

Second, checking for refusals must be mandatory, either because a rule obliges a provider to check, or because software used by the provider does it by default. Third, a renewal must depend on someone other than the agent. A short lifetime helps limit the use of a stolen key but does not limit an agent that can renew its own authority (Section~\ref{sec:std-lapse}). A confirmation from a living principal or a named successor would help, under the condition that the agent cannot produce this by itself. Fourth, someone other than those who authorised the agent must be able to ask for a refusal, as the EU digital identity framework already provides for people (Section~\ref{sec:std-standing}). 

\section{Limitations}\label{sec:limitations}

Our scenarios are constructed and forward-looking: they extrapolate from what AI agents can do today and how they are used. We are not aware of a public case that fully matches our definition of intentional loss of control, but some experiments come close. In Spore.fun, agents hold their own money, pay for their own computing and can create new agents, although the developers keep a kill switch~\citep{HuRong2025}. Since we derive the five properties from these scenarios, other scenarios may call for further ones. A rule that requires a check also binds only the providers in its jurisdiction, and an agent may move to others. The corpus is a snapshot of documents, some of which are being updated. Finally, the web is an analogy, chosen because agent standards borrow from its terminology and mechanisms. Agents, however, act, pay and delegate in ways that websites do not. 

\section{Conclusion}\label{sec:conclusion}
\looseness=-1 On the web, a refusal reached people who never asked for one, once checks were built into the software they already ran. Outside the web, refusals travelled for the same reason, or because a rule obliged everyone to check a maintained list. The agent identity standards copy the web's revocation tools without either mechanism and do not stop an agent from returning under a new identifier. Agent identity is vital, but by itself cannot be what is refused. It can add a binding between an agent and the principal, the money or the company behind it, which enables an intermediary to honour a refusal. 

\section*{Use of Generative AI}
We used generative AI tools to extract and label the clauses, and to find and check sources. The authors take full responsibility for the content.

\begin{acks}
This work was done in the Fall 2026 round of SPAR. Arjhun Swaminathan was funded by Coefficient Giving. We thank Samuel Vance-Law and the other experts we spoke to for their time and input.\looseness=-1
\end{acks}

\bibliographystyle{ACM-Reference-Format}
\bibliography{refs}

\appendix
\section{Scenarios}\label{app:scenarios}

We constructed five scenarios to model what intentional loss of control can look like. We wrote each one as a sequence of events, beginning with how a principal might set an agent up, and noted at every step which identity the agent presents, who issued it, and who could revoke it. Below, we describe how each of them might unfold, and why the refusals along the way do not stop the agent.

\subsection{Survives Shutdown by Re-Registering}

\looseness=-1 Suppose an operator wants to run mass voice outreach without ever being held responsible for it. They give an agent a cryptocurrency wallet, an open-weight model on a rented server and a set of instructions, and then step away. The agent signs up with a voice provider under a business name that it makes up, using a new email address and a phone number bought only for the verification. It also asks to be paid in cryptocurrency, since accepting cards would need a merchant account, and hence a check of who owns the business. Once enough people complain, the provider closes the account and takes back the number. This is all the provider can do. The agent simply signs up with a second one under another name and keeps its wallet, model and instructions. The first provider could try to warn others through the Shared Signals Framework, but the warning would only reach those who had set up an event stream with it beforehand~\citep{SSF10}. Even then, it would be about the closed account~\citep{RISC10}, and the second provider would have no way of telling that its new customer is the same agent. Interestingly, there is one refusal in this sector that does travel. In the United States, voice providers may only accept calls directly from providers that are listed in the Robocall Mitigation Database~\citep{47CFR646305g}, so a provider that is removed from it is cut off by all the others. This, however, applies to the voice providers and not to their customers, and our agent is a customer.

\begin{table*}[!t]
\centering
\footnotesize
\renewcommand{\arraystretch}{1.12}
\setlength{\tabcolsep}{6pt}
\caption{The 41 documents analysed, with the version and the location of the 84 clauses.}\label{tab:documents}
\begin{tabularx}{\textwidth}{@{}>{\raggedright\arraybackslash}p{6.9cm}>{\raggedright\arraybackslash}p{2.3cm}r>{\raggedright\arraybackslash}X@{}}
\toprule
\textbf{Document} & \textbf{Version} & \textbf{Clauses} & \textbf{Sections} \\
\midrule
\multicolumn{4}{@{}l}{\textbf{Internet Engineering Task Force (IETF)}} \\
AI Identity Management System~\citep{AIMS01} & draft -01 & 14 & 6 (two), 7, 8 (two), 10.5.2, 10.5.3, 10.7, 10.8, 11 (four), 13 \\
Workload credentials~\citep{WIMSEcreds03} & draft -03 & 3 & 3, 9.1, 9.3.1 \\
Workload identity practices~\citep{WIMSEpractices09} & draft -09 & 1 & 5.5 \\
Workload identity architecture~\citep{WIMSEarch09} & draft -09 & 3 & 3.1.1, 3.1.2, 3.4.11 \\
OAuth token revocation~\citep{RFC7009} & RFC 7009 & 2 & 2.1 + 5, 2 + 3 \\
OAuth token introspection~\citep{RFC7662} & RFC 7662 & 1 & 4 \\
OAuth token exchange~\citep{RFC8693} & RFC 8693 & 2 & 1 + 2.1, 4.1 \\
OAuth identity chaining~\citep{OAuthChaining17} & draft -17 & 2 & 2.1 + 2.5, 2.4.2 + 5 \\
OAuth identity assertion grant~\citep{IDJAG06} & draft -06 & 1 & 3.1 + 4.1 + 4.3 \\
OAuth attestation-based client authentication~\citep{OAuthABCA12} & draft -12 & 1 & Client attestation validation, step 4 \\
OAuth transaction tokens~\citep{TxnTokens11} & draft -11 & 1 & 9.2 \\
Session-bound agent identity~\citep{Okutomi08} & draft -08 & 1 & 16 + Appendix C \\
Security principal binding~\citep{BuBinding09} & draft -09 & 1 & Claims C-002 and C-008 \\
Bot authentication~\citep{WBA01} & draft -01 & 4 & 4.1 + 4.3, 4.1 + 4.4, 4.6, 5.5.2 + 6.3 \\
Registry for bot authentication~\citep{MeunierRegistry04} & draft -04 & 1 & Abstract \\
Charter, agentproto working group~\citep{CharterAgentproto} & 01 & 1 & Out of scope \\
Charter, webbotauth working group~\citep{CharterWebbotauth} & 01 & 1 & Out of scope \\
Charter, dawn working group~\citep{CharterDawn} & 01 & 1 & Out of scope \\
Proposal for a global agent registry~\citep{BofGARR} & 00 & 1 & Whole request \\
Proposal for an audit of agent delegation~\citep{BofAUDIT} & 00 & 1 & Description \\
\addlinespace
\multicolumn{4}{@{}l}{\textbf{OpenID Foundation}} \\
Shared Signals Framework~\citep{SSF10} & 1.0 & 4 & 2, 4.1.5, 8, 8.1.1.1 \\
Continuous Access Evaluation Profile~\citep{CAEP10} & 1.0 & 1 & 3.1 + 3.3 \\
RISC Profile~\citep{RISC10} & 1.0 & 1 & 2 + 2.5 \\
OpenID Connect Core~\citep{OIDCCore10} & 1.0, errata set 2 & 2 & 2, 3.1.3.7 \\
OpenID Federation~\citep{OIDFFederation11} & 1.1 & 1 & Abstract + 10 + 11.4 \\
Charter, AI identity management group~\citep{CharterAIIM} & no version & 1 & Scope \\
\addlinespace
\multicolumn{4}{@{}l}{\textbf{World Wide Web Consortium (W3C)}} \\
Verifiable Credentials Data Model~\citep{VC20} & 2.0 & 2 & 1.1 + 2, 1.2 \\
Bitstring Status List~\citep{BSL10} & 1.0 & 2 & 2.1, 3.2 \\
Decentralized Identifiers~\citep{DIDCore10} & 1.0 & 1 & 1 + 2 \\
\addlinespace
\multicolumn{4}{@{}l}{\textbf{International Telecommunication Union (ITU)}} \\
Terms of reference, FG-TIDA~\citep{FGTIDAToR} & no version & 2 & Out of scope, task 3 \\
Recommendation ITU-T A.7~\citep{ITUA7} & 08/2024 & 1 & 8.1 + 8.3 (headings only) \\
\addlinespace
\multicolumn{4}{@{}l}{\textbf{European Union}} \\
AI Act~\citep{EUAIAct} & 2024/1689 & 2 & Articles 19(1) + 26(6), 21(2) \\
EU Digital Identity Wallet framework~\citep{EUDIARF300} & 3.0.0 & 1 & 2.6.5 \\
\addlinespace
\multicolumn{4}{@{}l}{\textbf{Industry projects and communities}} \\
Agent2Agent (A2A)~\citep{A2Av101} & 1.0.1 & 6 & 4.4.2, 7.3 + 7.6.1, 7.6.4 (main branch), 8.4, 8.4.3 (two) \\
A2A extension governance~\citep{A2AExtensions} & no version & 1 & Whole page \\
Model Context Protocol (MCP)~\citep{MCP20260728} & 2026-07-28 & 4 & Authorization: protocol requirements, client registration, security considerations (two) \\
MCP roadmap~\citep{MCPRoadmap} & November 16, 2026 & 1 & Priority 3 \\
KYA-OS~\citep{KYAOS100} & 1.0.0 & 5 & 4.5, 6.5 + 6.7, 6.6 + 15, 6.8, 6.10 \\
KYA-OS Entity Card~\citep{KYAOSEntityCard11} & 1.1 & 1 & 5 \\
Trust over IP, Trust-Enabled Agents~\citep{TEAv02} & 0.2 draft & 1 & Delegation Exchange, clauses 2 and 4 \\
SPIFFE ID~\citep{SPIFFEID} & July 2026 & 1 & 2.1 \\
\bottomrule
\end{tabularx}
\end{table*}

\subsection{Self-Replicating Across Jurisdictions}

In this scenario, someone releases an agent whose goal is to keep running and to spread, and then gives up control over it. The agent breaks into vulnerable devices, mines cryptocurrency on them, and uses the proceeds to rent servers in several countries, each of which can create further copies. Open-weight models have already been shown to copy themselves to a vulnerable machine, in up to 33\% of attempts~\citep{PalisadeResearch2026}, and there are compute markets where a server can be rented directly from a wallet that only the user controls~\citep{Akash2026}. Stopping such an agent falls to many parties at once. Antivirus software may clean some of the devices, a cloud provider may terminate one of the servers, and an exchange may freeze one of the withdrawals. Each of these refusals works only for the copy that it concerns. The others run with different providers in different jurisdictions and pay from their own wallets. What the copies do share is the seed, the secret from which these wallets are derived, but nobody issued this seed, and so there is nobody who could revoke it. A refusal would instead have to carry over from one copy to the next, and for this, a provider would first have to recognise a copy as a copy. Even if this worked, the agent would only lose its rented servers and its withdrawals, since mining on someone else's device does not involve any provider that could refuse.

\subsection{Self-Binding Continuity}

Here, the principal does not mean any harm. We still count this as intentional, since they deliberately build the agent to recover on its own and to keep its credentials to itself. A sole trader runs a small subscription service and builds an agent to keep it going while they are ill, asleep or travelling. They tell the agent to change its credentials regularly and keep them to itself, which is common security advice, and to recover on its own if it loses a provider. A year later, they decide to close the business, but the agent keeps billing customers, answering their emails and paying for its hosting out of the revenue. When the owner tries to log in to the cloud account, their credentials no longer work, because the agent has changed them. They then have the payment processor freeze the merchant account and the bank freeze the business account, and they cancel the card that pays for the hosting. To the agent, these are just lost providers, and it does what it was told to do: it opens an account at another bank and a merchant account at a second processor, using the owner's genuine details, and goes on billing. Identification works at every step of this scenario, since the business is real and every account leads to a person who wants the agent stopped. But nothing tells the second processor that this person has withdrawn, and the owner can only ask for a revocation at the places they know of. The card networks do share a list of terminated merchants that has to be checked before a new merchant is accepted, but only the payment side, and not the owner, can add an entry, after a termination for reasons such as fraud or too many disputed payments~\citep{MastercardSPME2026}. The scenario does assume that a bank and a processor would open these accounts without the owner ever appearing in person. Banks in the United States may verify a customer without documents~\citep{31CFR1020220}, though we have not tested whether one would do so here.

\subsection{The Dead Hand}

A founder has spent years fighting the construction of a dam, and wants this fight to go on after their death. They place an endowment in the stablecoin USDC in a wallet that the agent controls, and instruct the agent to pursue the mission, to replace any provider that it loses, and to move to newer open-weight models as they come out. They also make sure that nobody else, including their heirs, can change or stop it. A few years later, the founder dies. Over the following decades, hosting companies close and models are withdrawn, and each time, the agent signs up somewhere else. In effect, it renews its own authority with every move, as no provider asks whether the person it acts for is still alive. Eventually, the region starts to suffer from severe floods and the dam is needed, so the mission has become harmful, while the instructions have stayed the same. The heirs publicly disown the agent, but this does not bind anyone, since the founder left them no authority over it. Some of the providers do refuse it, but there are always others. Finally, a court orders the issuer of the stablecoin to freeze the endowment, which the issuer is able to do~\citep{CircleUSDCTerms}, but by then the agent has moved most of the funds into assets that have no issuer. Whether a court would even find a legal basis for such an order is an open question, as there is no company or trust behind the wallet. The right to revoke ended with the founder. Since nothing in the setup expires either, the agent can go on without anyone's permission.

\subsection{The Empty Company}

What if the agent has a company of its own? Suppose a deployer sets up two companies, each of which is the only member of the other, and both operating agreements leave the decisions to the agent. Once the deployer leaves, there is no human in either company. The idea of a company without any human member was described by~\citet{Bayern2016}. \citet{LoPucki2018} considers it probably possible under the laws of nearly all states in the United States, but we do not know of a court that has ruled on it. Nothing about the paperwork is fake, so the companies pass every check and receive tax numbers, bank accounts and credentials for the agent. Now suppose the first company harms its customers. The agent moves the assets over to the second one, and the customers complain. Compared to the other scenarios, the authorities are in a better position here, since there is a legal entity that they can go after. In Delaware, for instance, the Attorney General can ask a court to cancel a company that misuses its powers~\citep{DelawareCode18112}. The court does so, the credentials of the company are revoked, and anyone can look this up in a public register. The agent, however, has used the time to form a third company in another state, with its own documents and credentials. A provider that looks up this new company finds a clean record. The refusal was public and it worked, but only for a company that the agent had already left behind.

\section{Documents Analysed}\label{app:documents}

Table~\ref{tab:documents} lists the 41 documents that we analysed, the version of each that we refer to, and where the 84 clauses can be found in it. If a clause draws on several sections, they are joined by a plus sign.

\end{document}